# When to use emulation and adaptive sampling for Sobol’ sensitivity analysis

Samantha M. Roth[a*] (samantha.roth@villanova.edu),
Haochen Ye[b] (yhaochen@umich.edu),
Jeremy C. Wang[c] (jeremy.c.wang.27@dartmouth.edu),
Robert E. Nicholas[d,e] (ren10@psu.edu),
Vivek Srikrishnan[f] (vs498@cornell.edu), and
Klaus Keller[c] (klaus@dartmouth.edu)

[a]Department of Mathematics and Statistics, Villanova University, 800 E. Lancaster Ave. Villanova, PA, USA 19085
[b]Department of Geosciences, The Pennsylvania State University, 116 Deike Building 223 North Burrowes Road, University Park, PA, USA, 16802
[c]Thayer School of Engineering at Dartmouth College, 15 Thayer Drive, Hanover, NH, USA 03755
[d]Earth and Environmental Systems Institute, The Pennsylvania State University, 217 Earth and Engineering Sciences Building, 656 White Course Drive, University Park, PA 16802
[e]Department of Meteorology and Atmospheric Science, The Pennsylvania State University, 502 Walker Building, 375 Steam Drive, University Park, PA, USA 16802
[f]Department of Biological and Environmental Engineering, Cornell University, 111 Wing Drive, Ithaca, NY, USA 14853

[*]Corresponding author

# Abstract

Models involving multiple uncertain input parameters often inform decisions. Understanding the relative importance of the uncertainty surrounding specific parameters can help to improve these models. Sobol’ sensitivity analysis, a popular tool for parameter ranking, can impose prohibitive computational demands for slow models, especially as the number of model parameters increases. Emulation and adaptive sampling can reduce the computational burden. Emulation replaces the computer model with a fast machine-learning model (emulator) trained on a smaller number of model simulations. Adaptive sampling can reduce the number of simulations needed for training. Selecting an approach for Sobol’ sensitivity analysis requires deciding which (if any) emulator to use and whether to sample adaptively. Here we develop guidelines to inform these decisions. Our guidelines compare the computational cost and accuracy of popular emulation-based approaches (Kriging, the Bayesian Adaptive Spline Surface (BASS), and an adaptive sampling method combined with Kriging (AKMCS)) relative to standard Sobol’ sensitivity analysis for several models. We find that for models with (i) run times of 1 second or less and up to 30 parameters or (ii) run times of 1 minute or less and up to 5 parameters, standard Sobol’ works best. For models with longer run times, and especially those with more parameters, emulation-based approaches can provide comparable results at lower computational cost. Specifically, for models with run times of 10 minutes to 10 hours and 2 to 15 parameters, we recommend AKMCS. For models with run times of 1 second to 1 minute and 10 to 15 parameters, we recommend either AKMCS or Kriging. For models with 20 parameters and a run time of 1 second to 10 hours, we recommend Kriging. For models with 30 parameters and more than 1 second run time, we simply recommend against AKMCS due to its inconsistent results compared to standard Sobol’.

# 1) Introduction

Complex models involving multiple uncertain input parameters are common in many applications such as risk management (e.g. [1-4]), reliability engineering (e.g. [5-6]), and medicine [7]. Large parametric uncertainties often drive considerable uncertainty surrounding model outputs. This uncertainty can impact decision-making [8-11]. Understanding the relative importance of parameters in terms of their contribution to output uncertainty can help efforts to better calibrate the models, reduce output uncertainty, and inform decisions [12-14].

Sensitivity analysis quantifies how much of the uncertainty surrounding a model’s output can be explained by uncertainty surrounding each of its parameters and their interactions [15]. Common motives for sensitivity analysis include parameter mapping, screening, and ranking [15]. Mapping identifies which combinations of parameter values lead to realistic model output values. This information can be used to further restrict the parameter space. Screening identifies which parameters have relatively small impacts on the model output variability. These parameters can then be fixed at nominal values to reduce the number of uncertainties to consider and, in turn, the computational burden of subsequent analyses. Ranking identifies which parameters contribute most to the variability in the model output. Efforts to gather information to reduce model output uncertainty can then focus on these parameters. Here we focus on the task of parameter ranking.

Sensitivity analyses are either global or local. Local sensitivity analysis varies one parameter at a time [16]. Global sensitivity analysis considers the entire multidimensional parameter space [17-18]. Unlike local sensitivity analysis, global sensitivity analysis can identify nonlinear and interaction effects of multiple parameters [19]. This is crucial, as interactions between parameters can drive most of their impact in real-world models [20]. This study focuses on global sensitivity analysis.

The Sobol' method is a popular approach to global sensitivity analysis for ranking [21]. Sobol’ sensitivity analysis is variance-based, meaning that it quantifies the importance of each parameter and each interaction between parameters in terms of its contribution to the model output’s variance. There are, of course, other methods for global sensitivity analysis such as Extended Fourier Amplitude Sensitivity Testing (eFAST) [22]. eFAST also provides a variance-based global sensitivity analysis, but it involves a transformation from the parameter space to the frequency space and requires assignment of appropriate frequencies to obtain reliable results [22]. Furthermore, eFAST faces challenges handling discontinuous models [15]. Here we focus on a single global sensitivity analysis method for simplicity and choose the Sobol’ method due to its common use, relative ease of implementation and interpretation of results, and capability to handle discontinuities [15].

We define a parameter setting as a set of assigned values for all of the parameters. As the number of parameters increases, the Sobol’ method typically requires increasing sample sizes of parameter settings [15]. As a result, choosing the standard approach to Sobol’ sensitivity analysis (we use the shorthand of standard Sobol’) can impose prohibitive computational demands for typically available computational environments when the model is slow, especially as the number of parameters increases [12; 23-24]. For computer models with a large number of parameters, analysts typically apply a screening technique like the Method of Morris [25] to reduce the number of uncertain parameters before ranking the relatively small number of remaining uncertain parameters [26-27].

Combining emulation with Sobol’ sensitivity analysis can reduce the computational burden [28-29]. Emulation-based approaches first require running the computer model at a relatively small number of parameter settings to produce outputs. These pairs of parameter settings and corresponding outputs comprise the training data. Next, analysts use the training data to fit a statistical model, or emulator, that can quickly approximate the computer model output. They can then use approximate model outputs from the emulator instead of the original model outputs in the sensitivity analysis. Because fitting an emulator usually requires fewer model simulations than performing Sobol’ sensitivity analysis on the model output itself, this approach can reduce the computational burden of Sobol’ sensitivity analysis for slow computer models.

Choices in the emulation process can be crucial, as the accuracy of the sensitivity analysis results can depend on the quality of the emulator. Many types of emulators are used for sensitivity analysis, including Kriging, Bayesian Adaptive Spline Surfaces (BASS), and polynomial chaos expansions (PCE) [28-32]. Kriging, or Gaussian process emulation, is a simple method deriving its predictive ability from its flexible covariance. Sobol’ sensitivity indices must be estimated numerically with the Kriging emulator, meaning the emulator must approximate model simulations at many parameter settings. On the other hand, the BASS and PCE emulators rely on polynomial expansions to allow Sobol’ sensitivity indices to be computed analytically, i.e. without Monte Carlo error [30-31]. For simplicity, we consider a subset of emulators: one which allows for calculating Sobol’ sensitivity indices analytically and one for which Sobol’ indices must be computed numerically. To represent emulators for which Sobol’ indices must be computed numerically, we choose Kriging due to its popularity across a wide range of applications [33-35]. Like Kriging, PCE faces challenges when emulating computer models with many parameters, while BASS was developed to more efficiently handle such challenges [31; 36]. For this reason, we choose BASS to represent emulators which allow for numerical calculation of sensitivity indices.

Adaptive sampling can further reduce the computational burden of Sobol’ sensitivity analysis by reducing the amount of training data needed to fit the emulator [37-39]. This process starts by fitting the emulator with an initial training data set. Next, a learning function uses the emulator’s performance to identify areas of the parameter space where adding more training data may improve performance. This process repeats until the emulator’s performance is deemed adequate. Studies rely on adaptive sampling methods across a wide range of application areas such as structural reliability analysis and computational experimental design [40-43].

There are no guarantees that emulation and/or adaptive sampling will (1) reduce computational costs or (2) produce the same parameter rankings compared to standard Sobol’. The emulation and adaptive sampling processes both take time, and their computational costs often grow nonlinearly as the number of model parameters increases [44]. Emulation also introduces approximation errors. We can only know these approximation errors at parameter settings where we have evaluated the computer model, i.e. for the training data. In turn, emulation-based approaches can lead to different parameter rankings from standard Sobol’. An emulator quantifies its predictive uncertainty to approximate the potential size of its prediction error at an unseen parameter value. Careful emulation of a computer model with many parameters can require a larger sample size to achieve an acceptable amount of predictive uncertainty (e.g., [45]).

Selecting an approach for Sobol’ sensitivity analysis requires deciding whether to use an emulator, and if so, which emulator to use and whether to sample adaptively. An ideal emulation-based approach consistently produces the same parameter rankings as standard Sobol’ while reducing the computational cost. Characteristics of the computer model influence the benefits of emulation and adaptive sampling (e.g., [18; 46; 24; 19]). Choosing an approach for Sobol’ sensitivity analysis can hence pose nontrivial difficult decision problems.

Past guides on how to choose a method for global sensitivity have broken important new ground. Previous studies summarize and compare the computational costs of various global sensitivity analysis methods in a range of applications [20; 23-24; 43; 47-49]. For example, [43] compare numerical estimators used in variance-based sensitivity analysis, but they do not consider emulation-based approaches. To our knowledge the aforementioned studies are silent on the question of how the computational cost, accuracy, and consistency of emulation-based approaches change relative to standard Sobol’ for a range of computer models with different characteristics. We expand upon this previous research by using such comparisons to inform tailored guidelines for groups of computer models with similar characteristics.

Some factors that influence the benefits of emulation and adaptive sampling are easy to observe and use to categorize computer models. These include computer model speed and number of parameters. On the other hand, factors that pertain to the model structure, such as the degree of nonlinearity and the amount of interaction between parameters, are not immediately obvious without detailed analysis or expert knowledge. In addition, factors associated with the emulation process - such as randomness in the processes of generating the training data and fitting the emulator - can influence the results. In our study, we use numerical experiments to inform guidelines for groups of computer models with the same speed and number of parameters while addressing the impacts of randomness and model structure.

We vary model speed, structure, number of parameters, and the random seed used. We consider six numbers of parameters, nine model speeds, four model structures, and four random seeds. To evaluate different model structures, we consider two fast test models whose number of parameters is flexible: a simple polynomial and Sobol’s G function [18]. We also consider two more complex and computational demanding hydrological models, each with a fixed number of parameters: the Hymod model [50] and the Sacramento Soil Moisture Accounting (SAC-SMA) model [51]. To evaluate the impact of the number of parameters, we vary this feature in the flexible test models. To consider the impact of speed, we manually vary the model run times. Finally, for each model structure, number of parameters, and run time, we repeat our experiment using different random seeds to consider the impact of randomness.

We compare standard Sobol’ [21], two emulation-based approaches with competing emulators, and one emulation-based approach which makes use of adaptive sampling. We analyze two emulators: (i) Kriging [33] and (ii) Bayesian Adaptive Spline Surface (BASS) [31]. For emulation combined with adaptive sampling, we analyze an active learning reliability method combining Kriging and Monte Carlo Simulation [40]. We compare these approaches in terms of computational time required, accuracy of parameter rankings, and the consistency of both of these qualities across models with different internal structures and different random experiments. Because standard Sobol’ uses the model outputs directly, we treat the parameter rankings it produces as the benchmark against which we evaluate the emulation-based approaches.

We organize this paper as follows: in section 2.1, we describe the experimental design. In section 2.2, we introduce the computer models and experimental design. In section 2.3, we describe the Sobol’ sensitivity analysis approaches in more detail. In section 2.4, we detail our analysis of the results. In section 3, we provide the main results. In section 4.1, we discuss the limitations to our study and describe future research directions. Finally, in section 4.2, we synthesize our conclusions.

# 2) Methods

## 2.1) Experimental design

We consider six variations of the number of model parameters (2, 5, 10, 15, 20, and 30) to cover the range of many simple to medium-complexity models (e.g. [9; 52-53]). For the two fast models, we consider all six listed numbers of parameters. For Hymod and SAC-SMA, we consider 5 and 10 uncertain parameters, respectively. For higher-complexity models with many parameters (say, more than 100), it is often infeasible to consider all the parameters at the same time due to the computational constraints. Dealing with these complex models often requires a pre-selection or a dimension-reduction process [45].

We consider nine model run times ranging from extremely fast to extremely slow, at least for models with formal sensitivity analyses: 1 millisecond, 10 milliseconds, 0.1 second, 1 second, 10 seconds, 1 minute, 10 minutes, 1 hour, and 10 hours. For each computer model, we consider all run times by substituting the computer model’s recorded run time with the tested run time. For each combination of (i) computer model, (ii) number of parameters, and (iii) run time, we perform sensitivity analysis using the four considered methods for Sobol’ sensitivity analysis (see the workflow summary in Figs 1a and 1b). We record the total required computation time and total sensitivity indices for each. For our emulation-based methods, we repeat our experiment four times using different seeds to account for the randomness in generating training data and model-fitting. These initial training datasets are Latin Hypercube Samples (LHS) [54]. Finally, we consider a computational budget of one month and cut off computations once this threshold is reached.

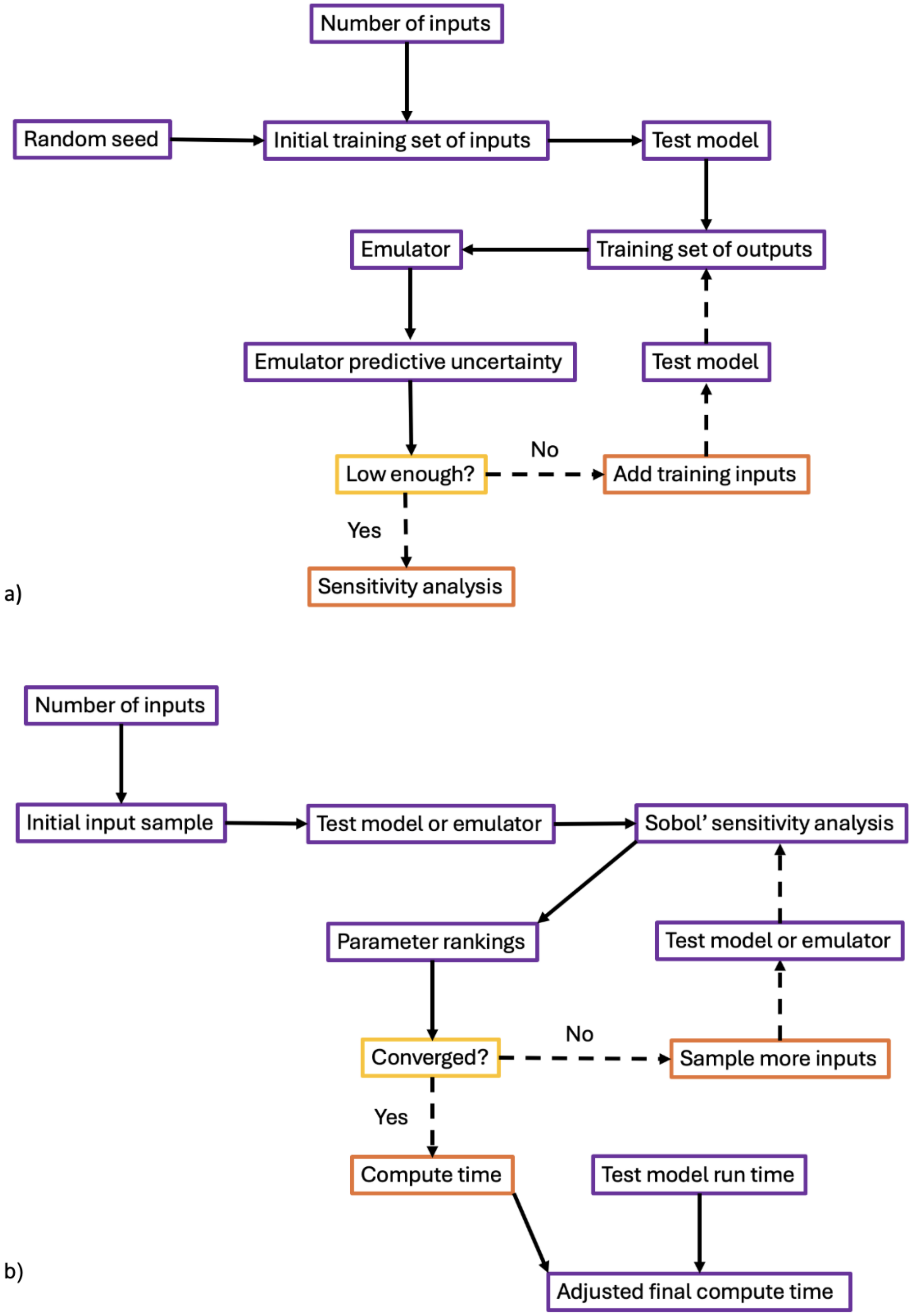

Figure 1) Workflow summary for the Sobol’ sensitivity analyses with (a and b) and without (b) an emulator. If the approach is emulation-based, the workflow described in (a) takes place before the workflow described in (b).

## 2.2) Models

### 2.2.1) Fast Models

We use two fast models with a flexible number of parameters and different model structures (and hence degrees of nonlinearity and interaction between parameters) to quantify and analyze how sensitivity analysis results differ depending on model structure. We only consider deterministic models with a single scalar output for simplicity. We select the two fast models to be Sobol’s G function and a simple polynomial.

Sobol’s G function is a popular function to use as a benchmark for sensitivity analysis (e.g., [16-18]. For any positive integer $P$, we define Sobol’s G function with $P$ parameters $x_1, x_2, ..., x_P$ and user-defined constants $a_1, a_2, ... \; a_P$ as follows:

$$y = \prod_{i=1}^{P} \frac{|4x_i - 2| + a_i}{1 + a_i}. \tag{1}$$

We set each $a_i = i$ so that parameter $x_i$ has greater importance than parameter $x_{i+1}$ for all $i \in \{1,..., P - 1\}$ [19]. We set the sampling distributions for all parameters to be Uniform(0,1) for simplicity.

We also consider a simple polynomial function for comparison. The polynomial with $P$ parameters is the sum of $P$ terms. For $i \in \{1,..., P\}$:

1. If $i$ divided by 3 has a remainder of 1 or 0, then term $i$ is equal to $i * x_i$, and
2. If $i$ divided by 3 has a remainder of 2, then term $i$ is equal to $i * x_i^2 * x_{i-1}$.

With the given polynomial structure, we do not expect a monotonic relationship between the value of $i$ and the importance of $x_i$.

### 2.2.2) Hydrologic models

We consider two hydrological computer models for comparison: (i) the Hymod Rainfall-Runoff model [50] and (ii) the Sacramento Soil Moisture Accounting model (SAC-SMA) [51]. Hymod is a parsimonious model described by a rainfall excess model based on a probability distribution model [50]. Hymod simulates the process of rainwater runoff through the soil layer and different reservoirs. The output of Hymod is flow discharge, and the five input parameters are: maximum soil water storage capacity ($C_{max}$), spatial variability of soil moisture capacity ($B$), division or the factor distributing between quick and slow reservoirs ($\alpha$), quick reservoir flow rate ($K_q$), and slow reservoir flow rate ($K_s$). Hymod is a popular model used as a benchmark in uncertainty and sensitivity analysis (e.g., [55-56]). Besides the input parameters, Hymod needs input data including watershed area, precipitation, and potential evapotranspiration. We use input data from an example dataset of Hymod’s implementation in R [57]. We adopt wide uniform parameter probability density functions for the model parameters centered on the best estimates in the example dataset and [55] (see Table S1 in S1 Supporting Information). Hymod delivers a time series as output. We transform the time series to a single scalar model output. We choose the Nash-Sutcliffe model Efficiency coefficient (NSE), a commonly-used scalar that quantifies the predictive skill of a hydrological model [58]. The supplement (S1 Supporting Information) provides additional details about this transformation.

The second hydrological model we consider is the Sacramento Soil Moisture Accounting model (SAC-SMA) [51]. SAC-SMA is a conceptual hydrological model that describes the changing process of soil moisture [51]. SAC-SMA includes a two-layer soil structure. Each layer tracks the change of water content and water flux (including evapotranspiration, surface runoff, and subsurface flow) under the impacts of gravity and tension. The output of SAC-SMA is a time series of total flow discharge. SAC-SMA has thirteen uncertain parameters, but for direct comparability with the other computer models, we consider uncertainty surrounding a subset of ten parameters (see Table S2 in S1 Supporting Information). We choose uniform distributions for each uncertain parameter Following [48], we specify the ranges of the uniform distributions and the input data (precipitation, evapotranspiration, and observed flow discharge). We also follow [48] in transforming the model’s output to a scalar by computing the mean absolute error (MAE). More details on the calculation of MAE, the parameters, and the parameters’ ranges are available in the supplement (S1 Supporting Information).

## 2.3) Approaches for Sobol’ sensitivity analysis

### 2.3.1) Standard Sobol’

First, we consider the standard approach to Sobol’ sensitivity analysis. Sobol’ sensitivity analysis uses variances to describe the uncertainty surrounding the model output and quantify the importance of each parameter and interaction [21]. Two key assumptions for Sobol’ sensitivity analysis are (i) all parameters are independent of each other, and (ii) the variance of the model output is finite [21]. These assumptions enable expressing the variance of the model output as the sum of the parts of the variance contributed by each parameter and each interaction:

$$V(y) = \sum_{i=1}^{P} V_i + \sum_{i=1}^{P-1} \sum_{i<j} V_{ij} + \ldots + V_{1,2,\ldots,P}. \tag{3}$$

Here $V(y)$ is the variance of the model output $y$. $V_i$ is the part of the variance explained by only parameter $x_i$ for $i \in \{1,\ldots,P\}$, where $P$ is the number of parameters. For $i, j \in \{1,\ldots,P\}$ and $i \neq j$ , $V_{ij}$ is the part of the variance explained by the interaction between $x_i$ and $x_j$, and so on. Modified sensitivity analysis approaches exist to deal with dependent parameters [59-60]. However, we do not consider dependent parameters in this study.

The first-order Sobol’ sensitivity index $S_i = V_i/V(y)$ is the proportion of the model output variance attributable only to $x_i$. The second-order sensitivity index $S_{ij} = V_{ij}/V(y)$ for the interaction between $x_i$ and $x_j$ is defined analogously, as are higher-order sensitivity indices. The total sensitivity index $T_i$ is the proportion of the model output variance attributable to $x_i$ and all of its interactions with other parameters. $T_i$ can be written as the sum of all terms in Equation (3) that contain the subscript $i$:

$$T_i = S_i + S_{ij} + \ldots + S_{ij \ldots P}. \tag{4}$$

We show the calculation of first-order and second-order contributions to the model output variance as examples:

$$V_i = V_{x_i}[E_{x_{\sim i}}(y|x_i)], \tag{5}$$

$$V_{ij} = V_{x_i,x_j}[E_{x_{\sim i,j}}(y|x_i, x_j)] - V_i - V_j. \tag{6}$$

We compute $E_{x_{\sim i}}(y|x_i)$ by taking the expectation of model output $y$ over all other parameters $x_{\sim i}$ given $x_i$ takes a certain value. Then by taking the variance of $E_{x_{\sim i}}(y|x_i)$ with respect to $x_i$, we get $V_i$, the part of the model variance attributable to parameter $x_i$ only. If $V_i$ is close to zero, changing only $x_i$ does not change the output greatly, meaning $x_i$ is not important on its own. Still, $x_i$ may have important interactions with other parameters. Similarly, we compute $E_{x_{\sim i,j}}(y|x_i, x_j)$ by taking the expectation of output $y$ over all other parameters $x_{\sim i,j}$ when $x_i$ and $x_j$ are fixed. We compute $V_{x_i,x_j}[E_{x_{\sim i,j}}(y|x_i, x_j)]$ by taking the variance of $E_{x_{\sim i,j}}(y|x_i, x_j)$ with respect to $x_i$ and $x_j$.

After subtracting the individual effects of $x_i$ and $x_j$ ($V_i$ and $V_j$), we get $V_{ij}$, the interaction effect of parameters $x_i$ and $x_j$. We can calculate higher-order terms using an analogous process.

For many computer models, the Sobol’ sensitivity indices must be estimated numerically. Many versions of numerical estimators (e.g. [18; 61-62]) and sampling strategies (e.g. [63-64]) have been developed. While differences between estimators and sampling strategies exist, they tend to require a large number of model evaluations to converge [12; 23]. The need for model evaluations increases with the number of uncertain model parameters [15]. We adopt the Sobol’ quasirandom number sequence as a sampling method [60]. We also adopt the Jansen estimator for total sensitivity [65] due to its high accuracy for both parameter ranking and approximating the true total sensitivity [62]. With these selections, we numerically estimate sensitivity indices using the “sensobol” package in R for (1) accessibility of our study to researchers across a wide range of fields and (2) separation of the model evaluation and sensitivity analysis steps, allowing the user to record the computational costs of each step separately [67].

We assess convergence of the rankings of the estimated sensitivity indices following [24]. Put simply, this approach determines that convergence is reached when a large percentage of different bootstrap samples produce similar enough parameter rankings. Specifically, we consider ranking estimates to be converged when:

$$Q_{k,l}^{95}(\rho_{k,l}) < 1 \text{, where} \tag{7}$$

$$\rho_{k,l} = \sum_{i=1}^{P} \left| R_i^k - R_i^l \right| \frac{max_{k,l}(T_i^k, T_i^l)^2}{\sum_{i=1}^{P} max_{k,l}(T_i^k, T_i^l)^2}. \tag{8}$$

We index the parameters with $i$ for $i \in 1, \ldots, P$ and the bootstrap samples with $k$ and $l$ for $k \neq l$ and $k, l \in 1, \ldots, N$. $N$ is the size of the bootstrap sample. $R_i^k$ and $R_i^l$ are the ranks of parameter $i$ based on bootstrap samples $k$ and $l$. These ranks are based on $T_i^k$ and $T_i^l$, the total sensitivity indices of parameter $i$ based on the same bootstrap samples. Higher total sensitivities correspond to higher rankings, indicating greater importance. Then $\rho_{k,l}$ is a weighted, adjusted rank correlation coefficient between bootstrap samples $k$ and $l$, where more important parameters are weighted more heavily. $Q_{k,l}^{95}(\rho_{k,l})$ is the 95% quantile of $\rho_{k,l}$ values taken over all pairs of bootstrap samples [24]. Convergence is reached when $Q_{k,l}^{95}(\rho_{k,l}) < 1$, meaning the weighted average difference in rankings between bootstrap samples is less than one position. If the convergence criterion is not satisfied, we increase the number of simulations from the computer model or emulator until it is.

### 2.3.2) Sobol’ with Kriging

Kriging is a popular emulation method that interpolates between known values of model parameters and outputs to predict the output at new parameter values [33;68]. The interpolation weights are based on the similarity between the new parameter value and parameter values used for training. The Kriging emulator uses a Gaussian process. As a result, any finite collection of model outputs follows a multivariate normal distribution. Kriging provides a predictive standard deviation to estimate its uncertainty for each approximation. Before fitting the emulator, we transform the training data by centering the output values so that their mean is zero and center and scale all parameter values so that they fall between zero and one. Finally, we use the “GPfit” package in R to perform Kriging emulation and assume the default setting of an exponential covariance function with a power of 1.95 [69].

Emulation-based methods require choosing the size of the training dataset. Previous research recommends starting with a sample size of ten times the number of parameters [70]. However, additional training data may be required depending on the desired emulator skill. First, we follow [40] by generating a LHS sample [64] of 20,000 parameter values for testing. We then train the emulator using a separate, smaller LHS sample of parameter values and corresponding model output values. For each of the 20,000 testing points, the Kriging emulator supplies a predictive mean and standard deviation. We choose a stopping criterion to decide when we have enough training data that (i) can be applied for any emulator and (ii) does not involve fitting the emulator multiple times at each step, which would greatly increase the computational cost of our experiment. Like [40], our stopping criterion specifies that the maximum predictive standard deviation must be below a certain threshold. However, we specify our threshold to be 5% of the range of all predictive means rather than the mean of all predictive means. We replace the mean with the range so that our stopping criterion enforces high precision even when the model’s output range is small relative to the size of the mean. If the maximum predictive standard deviation is less than the threshold, we declare the emulator’s precision to be sufficient. If the emulator's precision is insufficient, we increase the size of the training data by the number of parameters. We select the next parameter values at which to run the computer model by augmenting our initial LHS sample in such a way that maintains its Latin properties [54]. We repeat this process until the stopping criterion is satisfied. Note that our choice of stopping criterion influences the sample size required. We discuss this in more detail in section 4.1.

After the training process is complete, we record the total time needed for all of the model evaluations and fitting the emulator. Typically, fitting an emulator to a larger number of model evaluations requires more time due to the computational burden of inverting the covariance matrix. Next we replace the computer model with the emulator and perform Sobol’ sensitivity analysis using the approximate model outputs as described in Section 2.3.1. Finally, we record the total computational time and the sensitivity analysis results, i.e. the parameter rankings. For this approach, the total computational time equals the sum of the times for (i) model evaluation, (ii) emulation, and (iii) sensitivity analysis.

### 2.3.3) Sobol’ with AKMCS

Combining adaptive sampling with emulation can further reduce the computational burden of Sobol’ sensitivity analysis (e.g. [39-41;71]). Adaptive sampling can be useful because the amount of training data needed to fit an emulator can still be relatively large, especially when the computer model has many parameters.

In general, adaptive sampling for emulator training strategically selects the next parameter values to add to the training data based on the current training data and the emulator’s performance. Many adaptive sampling strategies exist and have been shown to decrease the amount of training data needed in many applications (e.g. [39-41; 71]). For example, a popular approach in reliability analysis adds the next parameter value where the emulator’s approximation of the model output is most uncertain or near a problem-specific unstable state [40].

Our adaptive sampling strategy selects new parameter values to add to the training data based on where the emulator’s approximations are most uncertain, adapting the AKMCS approach of [40]. As discussed in the previous section, we start with a small training data set and a much larger testing set of 20,000 parameter values. After fitting the emulator using the initial training data, we still obtain the emulator’s predictive mean and standard deviation at all testing points. We also use the same stopping criterion to determine whether we have enough training data. However, if we do not have enough training data, we run the computer model at the parameter setting with the largest predictive standard deviation. We add these parameter and output values to the training data then remove that parameter value from the testing data. We repeat this process until our stopping criterion is satisfied.

### 2.3.4) Sobol’ with BASS

The last approach we analyze is a combination of the Bayesian Adaptive Spline Surface (BASS) emulator with Sobol’ sensitivity analysis [31; 72]. The BASS emulator is a linear combination of basis functions, where the basis functions are tensor products of spline functions, plus a Gaussian error term [31]. We fit the BASS emulator using Reversible Jump Markov Chain Monte Carlo (RJMCMC) with the BASS R package [72]. We set the number of steps in the Markov chain to ensure a large enough effective sample size (>100) [73]. See [31] for more details about the form of the BASS emulator and model-fitting options.

BASS can provide advantages compared to the Kriging emulator when used for Sobol’ sensitivity analysis. For one, BASS requires no emulator evaluations to compute Sobol’ sensitivity indices [31]. This saves the computational cost of evaluating the emulator and eliminates Monte Carlo error from the sensitivity indices. Although the emulator evaluation time is typically low relative to that of the computer model, it can still be non-negligible. In addition, fitting the BASS emulator tends to be less computationally expensive than fitting the Kriging emulator when the computer model has a large number of parameters [36].

To train the BASS emulator, we adopt the same stopping criterion and approach for adding training data as used for the Kriging emulator (Section 2.3.2). However, because we fit the BASS emulator within a Bayesian framework, we evaluate the emulator’s predictive standard deviation by sampling from the posterior distribution of the emulator parameters (which are separate from the computer model parameters). Once the stopping criterion is met, we move on to the Sobol’ sensitivity analysis step. We obtain estimates of the Sobol’ sensitivity indices directly from the BASS emulator. These estimates correspond to different samples from the joint posterior distribution of the emulator parameters, not simulations from the BASS emulator. Therefore, if we determine the rankings are not converged using the criterion introduced in Section 2.3.1, we obtain more posterior samples by running the Markov chain for more steps rather than using the emulator to simulate more approximations of the model output. The supplement (S1 Supporting Information) provides more information about how the emulator fitting and sensitivity analysis steps differ for BASS.

## 2.4) Analysis

We focus the analysis on the question of how to select a consistently fast and accurate approach for Sobol’ sensitivity analysis. Our goal is to provide tailored guidance for computer models based on their speed and number of parameters while considering the impacts of randomness and model structure. In service of this goal, we address five questions for each combination of speed and number of parameters.

First, we ask: “Which approach, if any, can we expect to be fastest?” To address this question, we calculate the average computational time over all random seeds for each computer model using each approach. For each model, we label an approach fastest if its average computational time over all seeds is lowest. The fastest approach is not necessarily uniformly fastest across all seeds. If the same approach is fastest for all models, we would expect that approach’s computational efficiency relative to other approaches to be less affected by model structure than if the converse were true.

Second, we ask, “Do any approaches tend to be slowest across all models?” To address this question, we calculate both the average and maximum computational times over all random seeds for each model using each approach. For each model, we identify which approach has the largest mean and maximum computational times. In the main text, we report the approach for which the maximum is highest, and in the supplement, we report the approach for which the mean is highest. Defining “slowest” either way leads to broadly similar results.

Third, we ask: “Is standard Sobol’ fast enough to not need an emulator?” We answer this question by calculating the difference between the mean computational times of standard Sobol’ and the fastest approach for each model. If the fastest approach saves at most two days relative to standard Sobol’, and if this holds true for all computer models, we deem standard Sobol’ to be “fast enough.” We also consider standard Sobol’ fast enough when no emulator-based approach finishes within one month for every model and seed and standard Sobol’ does.

Fourth, we ask: “Do any approaches produce inaccurate parameter rankings?” To answer this question, we compare the parameter rankings from each emulation-based approach to those from standard Sobol’ sensitivity analysis. We treat standard Sobol’s parameter rankings as most accurate because they are computed using the computer model output instead of an emulator’s approximation of the computer model output. Of course, the numerical estimates still have some errors. We compare parameter rankings using the same weighted, adjusted average difference $\rho_{k,l}$ as in Equation 8, but instead of $k$ and $l$ representing two different bootstrap samples, they denote two different sensitivity analysis approaches. Particularly, we let $k$ denote standard Sobol’ and $l$ denote each of the emulation-based approaches: AKMCS, BASS, and Kriging. We compute $\rho_{k,l}$ for each of the computer models considered and each of the numbers of parameters considered. Note that lower values of $\rho_{k,l}$ indicate that the emulation-based approach produces more similar rankings to standard Sobol’, as desired. We report the maximum $\rho_{k,l}$ value across all random seeds for each emulation-based approach to consider the worst-case difference in rankings. A higher maximum $\rho_{k,l}$ value indicates less reliable rankings. The hypothetical model run times considered do not influence parameter ranking results.

Fifth, we ask: “What practical recommendations can we derive from our results?” We make these recommendations using a set of rules. When standard Sobol’ is “fast enough” as defined above, we recommend that. For a given number of parameters, if any emulation-based approach does not consistently produce accurate results for any model, we do not recommend it. If an approach is (1) accurate and (2) fastest (averaged over random seeds) for all models, we recommend it. If no approach satisfies (1) and (2), we recommend approaches that satisfy (1) and are not the slowest (averaged over random seeds) for any model. If we cannot recommend any approach based on the aforementioned criteria, we recommend against any approach that does not satisfy (1). If we cannot recommend against any approach that does not satisfy (1), we make no recommendation. In addition to our recommendations for which Sobol’ sensitivity analysis approach to use (or not use), we identify when the recommended approach is feasible based on our computational budget of 1 month.

# 3) Results

## 3.1) Computation time requirements

We do not find a consistently fastest approach across all computer models for more than half of the combinations of model run times and numbers of parameters considered (Fig 2). The region where no approach tends to be consistently fastest includes lower-to-middle values of run time and middle-to-upper values of number of parameters. Only standard Sobol’ and AKMCS have model run times and numbers of parameters where they are fastest across all tested model structures (Fig 2). For models with 1 millisecond run time and 2-20 parameters, standard Sobol’ is fastest. Standard Sobol’ is also fastest when the model has 5 parameters and its run time is 10 milliseconds. For models with 1 second run time and 2 parameters, AKMCS is fastest. As model run time increases, AKMCS becomes the fastest approach for models with up to 20 parameters.

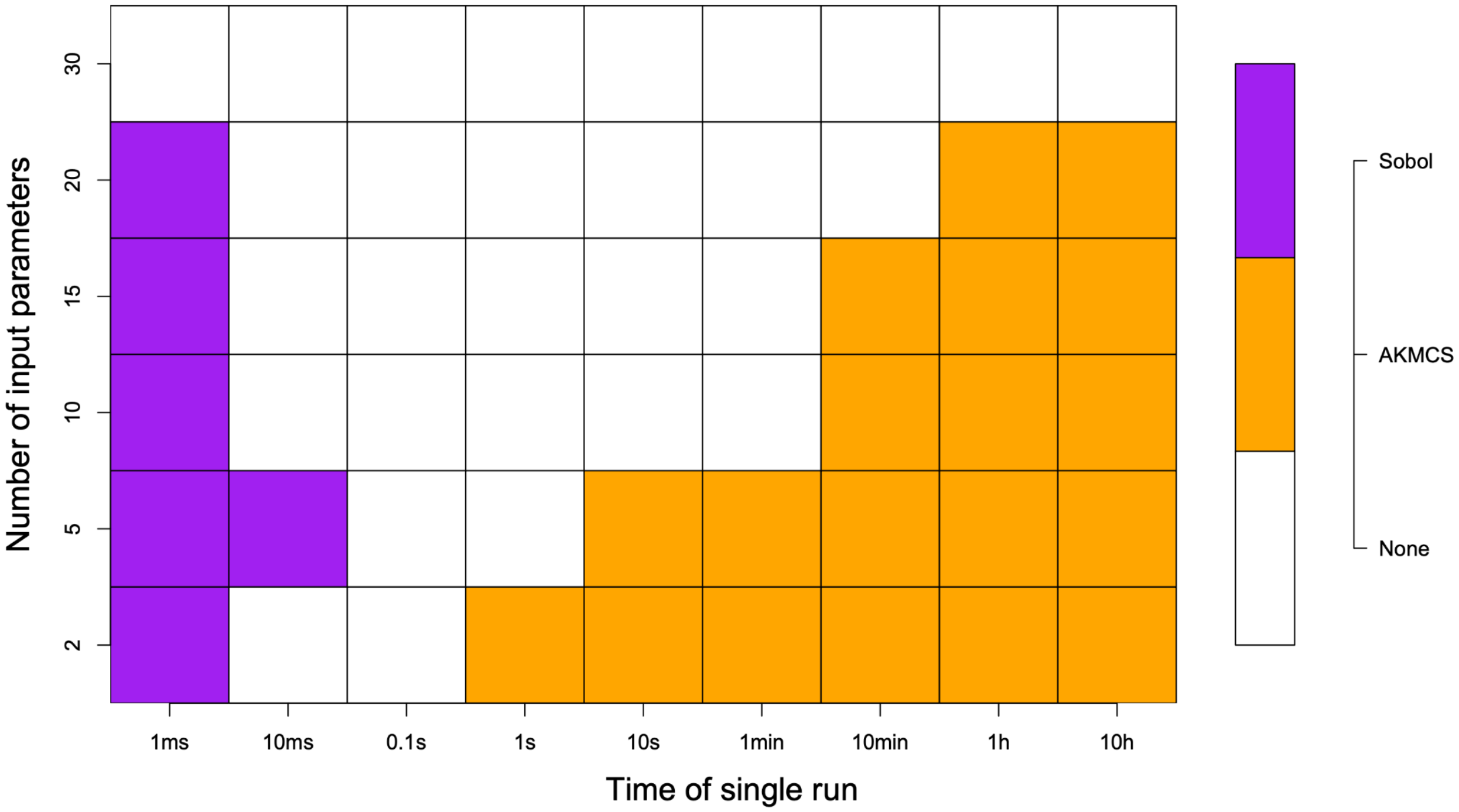

Figure 2) Shows for which combinations of model run time and number of input parameters is there a mean fastest approach across all considered computer models. Here, mean fastest means that the computational time was lowest when averaged across all random seeds. Orange indicates that AKMCS is fastest; purple indicates that standard Sobol’ is fastest, and white indicates that no approach was consistently fastest across all considered computer models.

In the overwhelming majority of cases, there is no consistently slowest approach across all models, where slowest is defined by having the maximum computational time over all seeds (Fig 3). However, some useful patterns exist for making recommendations. For example, Kriging is never the slowest approach except for the Hymod model which has five parameters. AKMCS is only the slowest approach when the model considered is the polynomial for combinations of 30 parameters and run times of 1 millisecond to 0.1 second or 15-20 parameters and run times of 1-10 milliseconds. For Sobol’s G function, standard Sobol’ is slowest for combinations of 15 parameters and 1-10 hour run times, and as the number of parameters decreases, standard Sobol’ becomes the slowest approach for faster run times. For the polynomial function, standard Sobol’ is also slowest in all of these cases, and even more. Standard Sobol’ is also slowest for run times of at least 1 second for SAC-SMA. We also see that BASS shows up as a slowest approach for ten parameters and a run time of one millisecond across all models, but with Sobol’s G function the number of run times for which BASS is slowest expands as the number of parameters increases, and with the polynomial, the number of run times for which BASS is slowest increases as the number of parameters decreases.

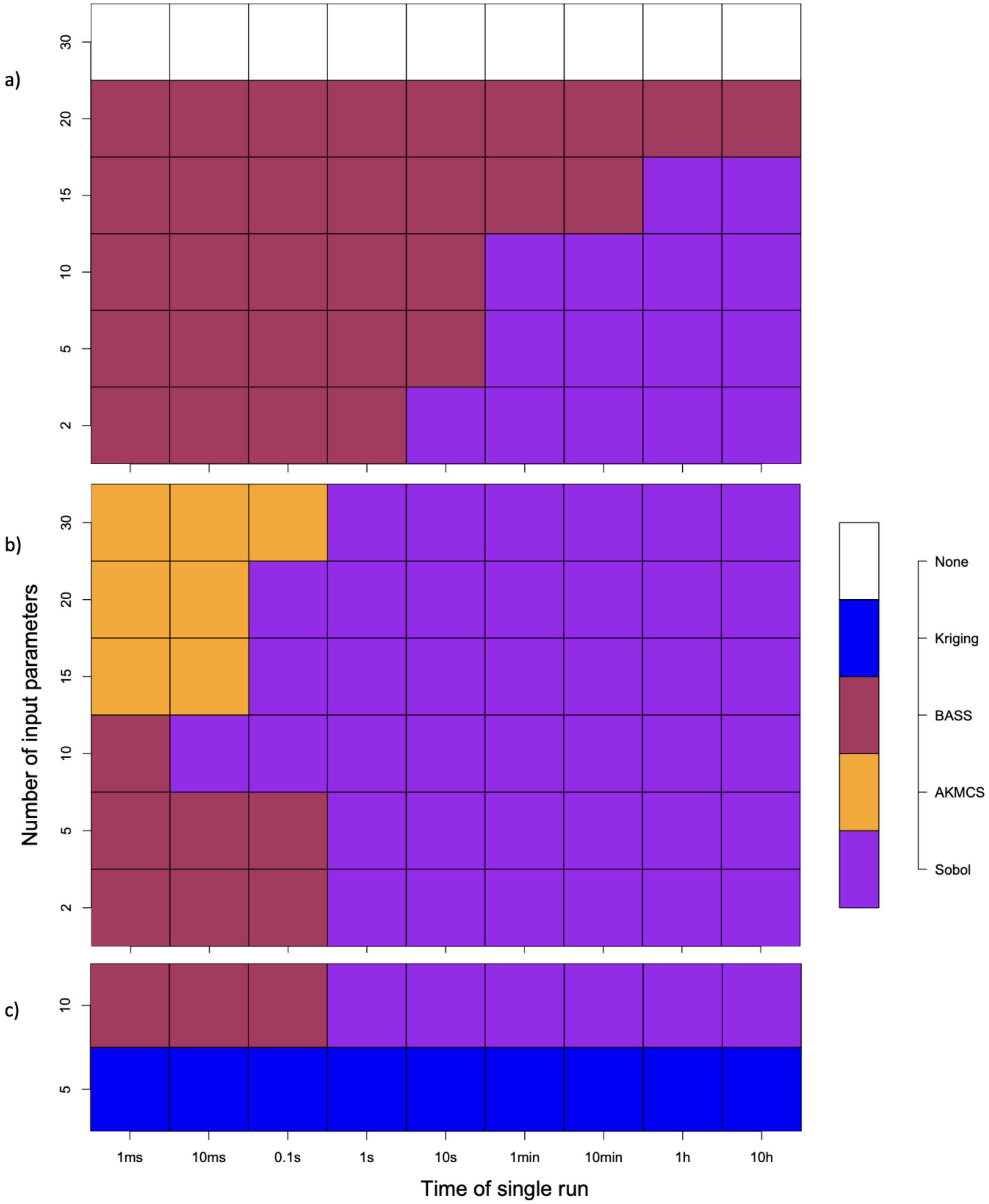

Figure 3) Approach for Sobol’ sensitivity analysis with the slowest maximum computational time across all random seeds when the model is a) Sobol’s G function, b) the polynomial function, and c) Hymod (bottom row) and SAC-SMA (top row).

We find that standard Sobol’ is fast enough to not require the use of an emulation-based approach in many cases (Fig 4). Specifically, when the model has a run time of 1 second or less, standard Sobol’ is fast enough for up to 30 parameters. For models with run times of 1 second to 1 minute, standard Sobol’ is fast enough if the number of parameters is 5 or fewer.

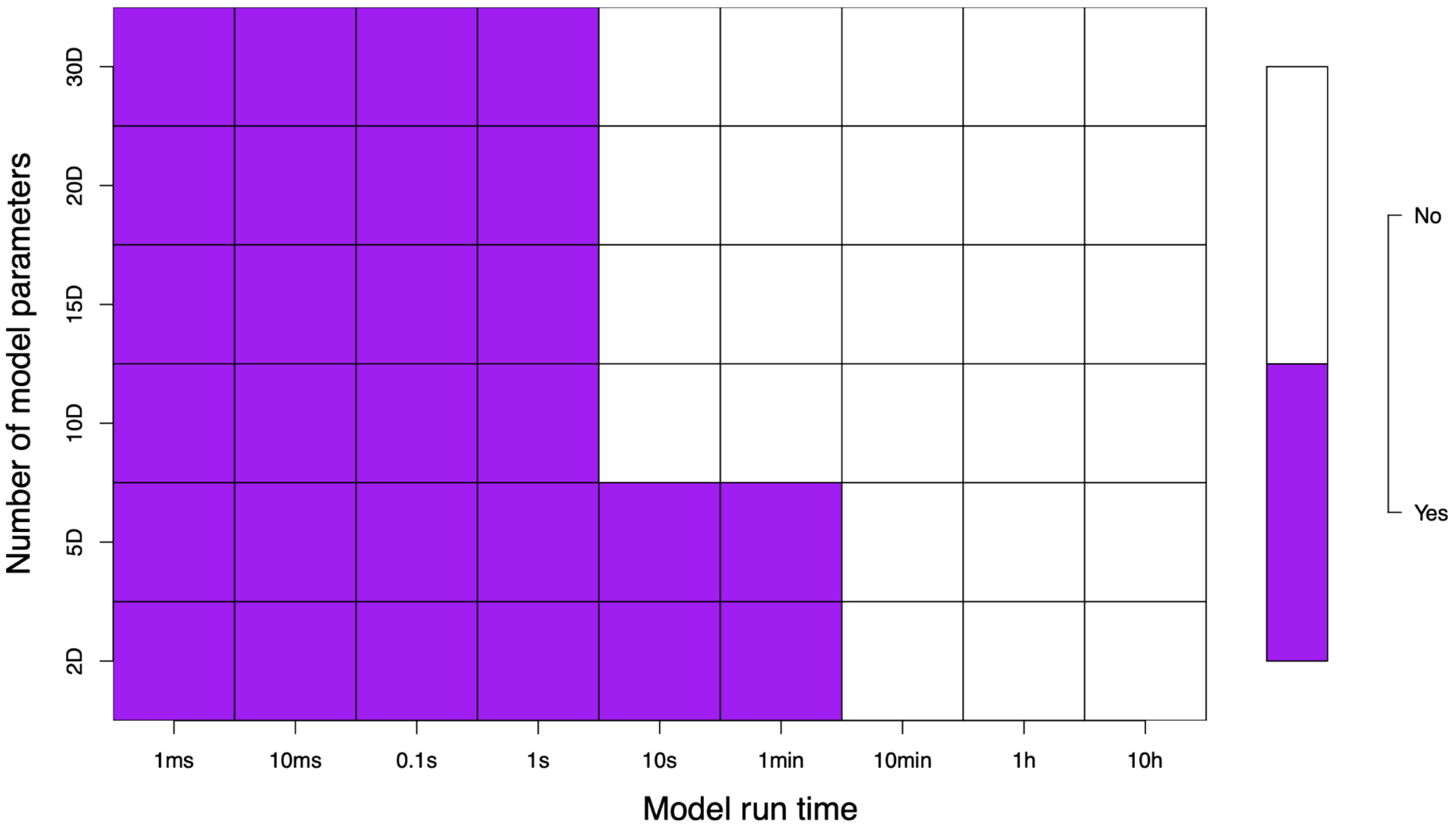

Figure 4) Is standard Sobol’ fast enough relative to the emulation-based approaches? If (i) the mean difference between computational times of standard Sobol’ and the fastest approach for each model is two days or less, and if this holds true for all computer models, or (ii) no emulator-based approach finishes within one month for every model and seed and standard Sobol’ does, we deem standard Sobol’ to be “fast enough.”

## 3.2) Sensitivity analysis results

AKMCS is the least reliable emulation-based approach for producing accurate parameter rankings, while Kriging is the most reliable emulation-based approach (Table 1). According to our reliability metric (Section 2.4), AKMCS is least reliable for Sobol’s G function when there are 5, 10, or 20 parameters, for the polynomial function when there are 5, 15, 20, or 30 parameters, and for both Hymod and SAC-SMA. BASS is least reliable for Sobol’s G function when there are 15 parameters and for the polynomial when there are 10 parameters. However, when BASS is less reliable than AKMCS, the $\rho_{k,l}$ value is less than one. As discussed in Section 2.3.1, this means that the weighted average difference in rankings is less than one position, a much less serious error. For Sobol’s G function, AKMCS yields one massive value of $\rho_{k,l}$ which is larger than that given by BASS by almost 10 positions. For these reasons, we consider AKMCS the least reliable approach for ranking parameters. For all models and numbers of parameters, Kriging never produces the least reliable rankings. Also, on only one occasion does it produce a $\rho_{k,l}$ greater than one, whereas the other two emulation-based approaches do this at least twice. For these reasons, we consider Kriging the most reliable approach for ranking parameters.

Table 1) Maximum weighted difference in parameter rankings compared with standard Sobol’ for each model. Values that are large enough to be concerning (greater than one) are bolded.

| Number of parameters | AKMCS | BASS | Kriging |
| --- | --- | --- | --- |
| Sobol’s G function | | | |
| 2 | 0 | 0 | 0 |
| 5 | 0.18 | 0.12 | 0.098 |
| 10 | 0.37 | 0.017 | 0.088 |
| 15 | 0.23 | 0.38 | 0.12 |
| 20 | **13** | **3.3** | 0.038 |
| Polynomial function | | | |
| 2 | 0 | 0 | 0 |
| 5 | 0.077 | 0.077* | 0.074 |
| 10 | 0.57 | 0.68 | 0.67 |
| 15 | 0.66 | 0.010 | 0.34 |
| 20 | **2.6** | 0.24 | 0.065 |
| 30 | **2.7** | 0.24 | 0.26 |
| Hymod | | | |
| 5 | **2.7** | **2.6** | **2.3** |
| SAC-SMA | | | |
| 10 | $7.3 \times 10^{-5}$ | $1.6 \times 10^{-5}$ | $9.6 \times 10^{-6}$ |

*smaller but rounded up

Accuracy in ranking parameters varies by the number of parameters and the model structure, with the worst performances generally being when the number of parameters is 20 to 30 and the best performances being when the number of parameters is 2. However, the performance can vary greatly for different model structures, even when the number of parameters is the same. For example, among the models tested with parameters, all emulation approaches produce rather high $\rho_{k,l}$ values (between 2 and 3) for the Hymod model. This indicates that the relationships between the parameters and output of Hymod lend to greater difficulty in estimating rankings with an emulation-based approach. Meanwhile, among the models tested with 10 parameters, all emulation approaches produce surprisingly low $\rho_{k,l}$ values (all less than 0.0001) when the computer model is SAC-SMA. This indicates that the relationships between the parameters and output of SAC-SMA lend themselves to easily estimating parameter rankings with an emulation-based approach.

## 3.3) Recommendations

We provide recommendations for each tested combination of model run time and number of parameters (Fig 5). Specifically, we recommend standard Sobol’ for models with (i) run times of 1 second or less and up to 30 parameters or (ii) run times of 1 minute or less and up to 5 parameters due to its simplicity and relatively low computational cost. Generally speaking, for slower models and slower models with more parameters, Sobol’ sensitivity analysis becomes computationally burdensome relative to emulation-based approaches. Specifically, we recommend AKMCS for models with run times of 10 minutes to 10 hours and 2 to 15 parameters. We recommend either AKMCS or Kriging for models with run times of 1 second to 1 minute and 10 to 15 parameters, and we recommend Kriging specifically for models with 20 parameters and a run time of 1 second to 10 hours. For models with 30 parameters and run times of more than 1 second, we simply recommend against AKMCS due to its inconsistent parameter rankings compared with standard Sobol’. We hypothesize that the chosen adaptive sampling strategy leads AKMCS’s parameter rankings to be less consistent with standard Sobol’ compared to other emulation-based approaches for 20 or more parameters. By adding training data only in areas of the parameter space where the emulator is least certain, this strategy may neglect areas of the parameter space that are more important to emulate accurately in order to produce accurate parameter rankings. Increasing the dimensionality of the parameter space may exacerbate such a problem.

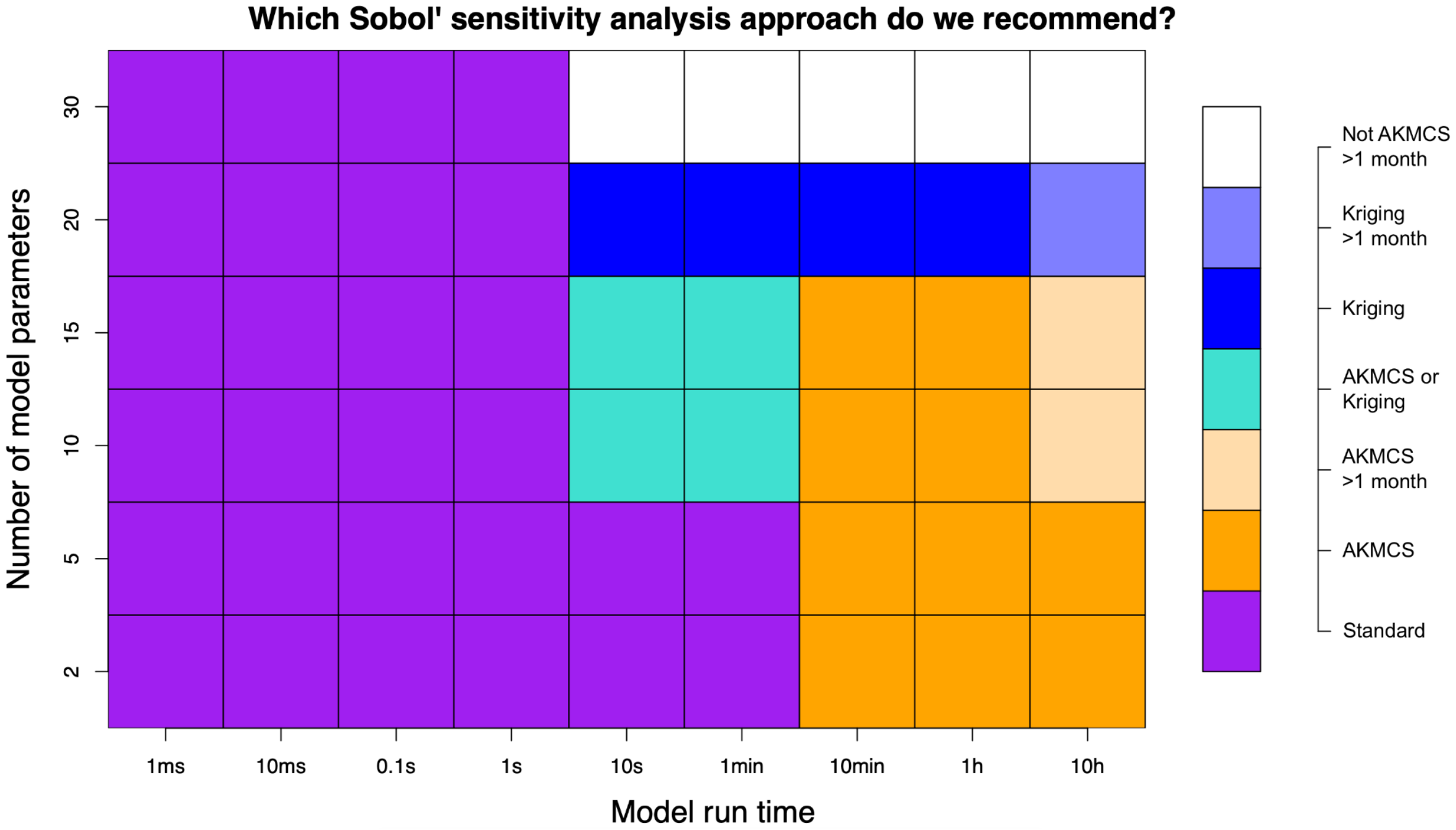

Figure 5) What approach to Sobol’ sensitivity analysis do we recommend (or not recommend) for computer models with the given characteristics? In addition, is Sobol’ sensitivity analysis using the recommended approach feasible given a computational budget of 1 month (based on the maximum computational time required across all models and seeds)?

Our results are specific to the tested combinations of model run time and number of parameters. While we test a fairly wide range of values for the number of parameters, we do not test every possible integer value between two and thirty to keep the computational cost of our experiments manageable. We also consider a wide range of values for the model run time. While we manually vary these in our computations, we compare results at a discrete set of values so that we may provide a finite set of recommendations. For a model with a run time and/or number of parameters that falls “between the grid cells” of our plots, we generally recommend roughly interpolating our recommendations for the grid cells it falls between. For example, if a model has six parameters and a run time of thirty seconds, standard Sobol’ will probably be fast enough. However, if the same model were to have nine parameters, we expect Kriging or AKMCS to provide large speedups. Generally, we do not find it appropriate to extrapolate results outside of the range of tested numbers of parameters and run times. However, we can say that for models with (i) at least 10 second run time and at least 30 parameters or (ii) at least 10 hour run time and 10 parameters, one should seriously consider using parallel computing resources for Sobol’ sensitivity analysis with one of the tested approaches.

# 4) Discussion

## 4.1) Caveats and Research Needs

We perform simple numerical experiments to characterize the accuracy, computational requirements, and consistency for several approaches to Sobol’ sensitivity analysis. We analyze the impacts of (i) the number of model parameters, (ii) model run time, (iii) model structure, and (iv) randomness on the relative performance of each approach. We use a relatively simple approach with the aim to increase transparency and simplify reproducibility. The simplicity of our approach introduces caveats. Here we briefly discuss key caveats surrounding our choices of (i) computer models, (ii) sensitivity analysis goals and experimental design, (iii) stopping criterion in the emulator training stage, and (iv) parallelization.

First, our results depend on our sample of computer models. As our results demonstrate, the computer model structure can have a considerable impact on the relative performance of different sensitivity analysis methods. Open questions include how considering different computer models (e.g. wave propagation models as studied in [74-75]) may change our results and what other patterns may emerge. In addition, the model run time is a property inherent to a given model, but in our analysis, we vary the model’s run time manually when calculating the total computational time needed for each approach. We make this choice to keep the demands of our experiment within our computational budget, but results may vary if we were to consider computer models which truly take ten hours to run, for example. Our analysis focuses on deterministic and univariate response models and remains silent on models with stochastic, multidimensional, categorical, or functional outputs. Considering any of these types of models would require modifying the sensitivity analysis approaches we consider [31; 76-78].

Second, our chosen purpose and experimental design for Sobol’ sensitivity analysis also limits the conclusions we can draw from our analysis. There are other reasons to perform Sobol’ sensitivity analysis which we do not consider, including screening, mapping, and less commonly, estimation of total sensitivity indices [15, 24]. For these different goals, we would apply different convergence criteria at the sensitivity analysis stage, possibly leading us to arrive at different recommendations. For example, if our goal were screening, we would expect to recommend standard Sobol’ more often, because the number of model runs required for convergence in screening would decrease, while the number of runs needed for emulator-training would stay the same [24]. If our goal were estimating the total sensitivity indices precisely, we would expect to recommend standard Sobol’ less often, as more model runs are typically required for convergence in total sensitivity indices [24]. We would also need to compare the performance of each emulation-based approach relative to standard Sobol’ based on evaluation criteria specific to the purpose of the analysis. In summary, we cannot say whether our recommendations would remain the same if we were to perform Sobol’ sensitivity analysis for a different purpose than parameter ranking.

When computing Sobol’ sensitivity indices numerically, choices surrounding the sampling method (points in the parameter space at which we run the computer model or emulator) and estimator (quantity used to approximate a sensitivity index) can influence the computational cost and accuracy. We do not consider how varying the sampling method and estimator may influence our results, particularly the accuracy of the Kriging emulator. Its efficiency would likely be impacted minimally, as we determine how much training data is needed separately from sensitivity analysis, and simulating from the Kriging emulator is fast. This would not impact the BASS emulator as we compute its sensitivity indices analytically. The impact of these choices has already been studied for standard Sobol’ [66]. Because standard Sobol’ also estimates sensitivity indices numerically, its results are not error-free. However, because these indices are computed using the model output itself, we still deem this approach a justifiable benchmark against which to compare emulation-based approaches. One open research question is how to consider interactions between experimental design, estimator choice, and emulator choice in choosing a global sensitivity analysis method.

Third, our results depend on our choice of the criterion used to decide when we have enough training data for the emulators. We determine the amount of training data needed based on the predictive uncertainty of the emulator. We expect that small predictive uncertainty would reflect the emulator’s ability to interpolate with high accuracy. Intuitively, using a highly accurate emulator in sensitivity analysis should lead to accurate sensitivity indices. Using a sensitivity-driven stopping criterion to select the training data size might improve the emulator’s fitness for purpose but comes with nontrivial challenges. In the case of the Kriging emulator (and any other emulator for which sensitivity indices cannot be computed analytically), evaluating Sobol’ sensitivity indices requires using the emulator to simulate approximate model outputs [31]. The approximate model output from the emulator is its mean function. Because the emulator's predictive standard deviation is not involved, even a highly uncertain emulator could produce highly certain sensitivity indices if very many approximate model outputs are used.

Therefore, a sensitivity-driven stopping criterion would struggle to separately determine an appropriate training data size and an appropriate number of emulator simulations. Our approach avoids this issue by first determining how much training data is needed for adequately precise emulator simulations before using them for Sobol’ sensitivity analysis.

Using stricter stopping criteria can lead to increased needs for training data and computational time. Users with a tight computational budget may choose a more lenient stopping criterion (i.e. a larger threshold) to avoid running the computer model as many times, reducing the computational burden of all emulation-based approaches. However, this may lead to less accurate emulators, and, in turn, parameter rankings. We expect that a more lenient criterion would decrease the accuracy of all emulators. Finally, changing the threshold has the potential to change which emulation-based approach reaches the threshold first, and in turn, which emulation-based approach is fastest.

Finally, this study is silent on the effects of parallelization. In reality, evaluating model outputs of independent samples can be relatively easily parallelized by multiple cores or machines. Parallelization can drastically decrease the time needed for standard Sobol’, BASS, and Kriging by reducing the time needed for model evaluations. Parallelization is more complex for the AKMCS method, because by default one point is added at a time. Since standard Sobol’ is the only approach that does not involve fitting an emulator, considering parallelization would likely increase the number of situations where this approach is fastest. However, the criteria for adding points could be adjusted to add multiple. Out of the emulation-based approaches, we hypothesize that BASS will benefit most from parallelization. This is because BASS tends to require more computer model evaluations, and the RJMCMC algorithm used to fit the BASS emulator can be parallelized [31].

Overall, our choices of computer models, experimental designs, sensitivity analysis purposes, emulators of interest, and computational resources impact our results. Considering these limitations, our results approximate for Sobol’ sensitivity analysis: (i) for what model run times and numbers of parameters a consistently fastest approach exists, (ii) how much time can be saved by using the fastest approach, (iii) which approaches have the most variable computational demands, (iv) when fitting an emulator is worthwhile, and (v) the reliability of parameter rankings among emulation-based approaches. These findings can help to guide the selection of an approach for Sobol’ sensitivity analysis.

## 4.2) Conclusion

We compare the computational demands, accuracy, and consistency of different approaches for Sobol’ sensitivity analysis under several conditions. We adopt the standard Sobol' approach, while not error free, as a basis for comparison for the three emulation-based approaches: Kriging, BASS, and AKMCS. We evaluate these approaches under a number of conditions by varying factors that impact their performances: model run time, number of model parameters, model structure, and random seed. Through these experiments, we develop guidelines (see Fig 5) to help analysts decide which Sobol’ sensitivity analysis approach to select based on model characteristics that can be easily used for categorization: speed and number of parameters. We consider the model’s structure and randomness as sources of variability that can limit the generalizability of recommendations. Although the relative computational costs and reliability of different approaches for Sobol’ sensitivity analysis can vary substantially depending on these sources of variability, we still glean actionable insights for each considered combination of model speed and number of parameters.

Our results provide several general guidance to suggest promising method choices for Sobol’ sensitivity analysis based on model speed and number of parameters while considering the impacts of other factors like model structure and randomness. However, the decisions to use or not to use an emulator, which emulator to choose, and whether or not to sample adaptively should depend on individual analysis objectives, available computational resources, and, as much as possible, expert knowledge about model properties.

## Acknowledgements

This manuscript benefitted greatly from conversations with the Keller Lab Group. We are grateful to Arthur Moreno, Milo Moreno, and Lilikoy Rothwell for their valuable inputs. Computations were performed on the Pennsylvania State University’s Institute for Computational and Data Sciences’ Roar supercomputer.

# Supporting information

**S1 Supporting Information. Additional Analysis Details and Results.**